\documentclass[a4paper,11pt]{article}
\usepackage{jcappub}
\usepackage{lineno}
\usepackage[dvipsnames]{xcolor}
\usepackage[T1]{fontenc}
\usepackage[utf8]{inputenc}
\usepackage{aas_macros}
\usepackage{xspace}
\usepackage{booktabs}
\usepackage{bm}
\usepackage{microtype}
\usepackage{listings}
\usepackage{xurl}
\usepackage{cleveref}
\crefname{figure}{Fig.}{Figs.}\Crefname{figure}{Figure}{Figures}
\crefname{section}{Sect.}{Sects.}\Crefname{section}{Section}{Sections}
\crefname{subsection}{Sect.}{Sects.}\Crefname{subsection}{Section}{Sections}
\crefname{subsubsection}{Sect.}{Sects.}\Crefname{subsubsection}{Section}{Sections}
\crefname{equation}{Eq.}{Eqs.}\Crefname{equation}{Equation}{Equations}
\crefname{table}{Table}{Tables}\Crefname{table}{Table}{Tables}

\newcommand{\dd}{\mathrm{d}}

\newcommand{\pylevin}{\texttt{pylevin}\xspace}
\newcommand{\code}[1]{\texttt{#1}}
\newcommand{\jax}{\texttt{jax}\xspace}
\newcommand{\ccl}{\texttt{CCL}\xspace}
\newcommand{\hankl}{\texttt{hankl}\xspace}
\newcommand{\ncol}{n_\mathrm{col}}

\newcommand{\mA}{\mathsf{A}}
\newcommand{\mG}{\mathsf{G}}
\newcommand{\mW}{\mathsf{W}}

\title{Fast and differentiable integrals over products of Bessel functions for cosmological inference with \pylevin}

\author[a,b]{Robert Reischke}

\affiliation[a]{Ruhr University Bochum, Faculty of Physics and Astronomy, Astronomical Institute (AIRUB), German Centre for Cosmological Lensing, 44780 Bochum, Germany}
\affiliation[b]{Argelander-Institut f\"ur Astronomie, Universit\"at Bonn, Auf dem H\"ugel 71, 53121 Bonn, Germany}

\emailAdd{reischke@posteo.net}

\abstract{
We present an update to \pylevin that evaluates integrals over products of up to three Bessel functions using Levin's collocation method. Because the method is linear in the integrand, each integral becomes a fixed quadrature rule after the first call. Repeated evaluations on a CPU are two orders of magnitude faster than previously. Via \jax, the exported rules make the integrals differentiable and ready for GPUs. We also improved convergence for integrands that oscillate at frequencies similar to those of the Bessel functions.
We benchmark \pylevin on non-Limber angular power spectra, comparing with \texttt{SwiftC}$_\ell$, \texttt{Blast.jl}, \texttt{cloelib}, and \ccl, using the N5K challenge and versions of it with narrower redshift bins. On the default N5K, \pylevin is the most accurate code and 3--6 times faster than the next fastest. It stays accurate for narrow bins, where codes with a fixed comoving-distance grid lose accuracy, and resolves Gaussian kernels down to $\sigma_\chi = 25$\,Mpc. For \texttt{GLASS}-like top-hat shells projected onto a $3\times2$pt data vector for Rubin-LSST Y10, it biases the cosmological parameters by at most $0.003\sigma$ at 16\,ms per call. The Gaussian real-space $3\times2$pt covariance of an N5K-like survey takes 4.5\,s on a single core, at $10^{-6}$ accuracy. For correlation-function multipoles, \pylevin is 10--100 times faster than \hankl on a CPU and more accurate. On a single L4 GPU, a chain of redshift-space multipoles takes 48\,s, about $19\,\mu$s per likelihood evaluation, of which $2\,\mu$s come from the integration with \pylevin, and automatic differentiation gives the Fisher matrix at almost no extra cost. With \pylevin, oscillatory integrals are no longer the bottleneck in cosmological inference. 
}


\begin{document}
\maketitle
\flushbottom

\section{Introduction}
\label{sec:introduction}
First things first, numerically integrating highly oscillatory functions is notoriously difficult, as standard quadrature rules require many nodes to resolve oscillations accurately and therefore become computationally expensive. A common case in physics is integrals involving products of Bessel functions, where rotational or cylindrical symmetries can be exploited. These types of integrals appear everywhere in cosmology: angular power spectrum beyond the Limber approximation \citep[see, e.g.,][]{loverde_2008, leonard_2023}, correlation functions and their covariances \citep[see, e.g.,][]{schneider_analysis_2002, fang_2020, friedrich_dark_2020, reischke_onecovariance_2025}.   Correlation-function multipoles, their Gaussian covariance and window functions \citep[e.g.][]{karamanis_2021,grieb_2016,wilson_2017, beutler_2019, beutler_2021} contain Bessel functions Window matrices. Three-point statistics to model the anisotropic three-point correlation function and their Gaussian covariance \citep[e.g.][]{sugiyama_2021,slepian_rotation_2019} require products of up to three Bessel functions. This incomplete list could go on forever, but the general consesus is that there is a plethora of those integrals and evaluating them is very difficult.

 With the rise of emulators, which enable low-level model predictions virtually instantly while providing potential differentiability and GPU support \citep[e.g.,][]{spurio_mancini_cosmopower_2022, piras_cosmopower_jax_2023,2023MNRAS.519.2962E}, oscillatory integrals have become a bottleneck in the likelihood. Several strategies exist to compute them \citep[e.g.,][]{schoneberg_2018, grasshorn_2018, fang_beyond_2020}. Methods based on FFTLog \citep{hamilton_2000}, such as the one implemented in \hankl \citep{karamanis_2021} or the method in \citep{fang_beyond_2020}, are fast but tie the calculation to logarithmically spaced grids. Levin's method \citep{levin_1996, chen_2022} instead works for general integration limits and arguments and has been applied in cosmology before \citep[e.g.,][]{zieser_2016}. The non-Limber \citep{limber_1953, loverde_2008} integration challenge of the LSST Dark Energy Science Collaboration, N5K \citep{leonard_2023}, compared several such approaches for angular power spectra.

Over the past few years, compatibility with GPUs and, with it, auto-differentiability have become increasingly important, as they significantly speed up codes and enable gradient-based sampling \citep{duane_1987, hoffman_2014} and solvers. Platforms such as \texttt{CUDA} \citep{nickolls2008cuda} enable this and are accessible in \texttt{python} via \jax \citep{jax_2018} and in \texttt{julia} via \texttt{CUDA.jl} \citep{besard2019cuda}. Differentiable libraries such as \texttt{jax-cosmo} \citep{campagne_jaxcosmo_2023} and \texttt{LimberJack.jl} \citep{ruiz-zapatero_limberjack_2024} compute angular power spectra in the Limber approximation. Differentiable codes for non-Limber angular power spectra, such as \texttt{SwiftC}$_\ell$ \citep{2026JCAP...01..043R} and \texttt{Blast.jl} \citep{chiarenza_blast_2024, 2026OJAp....972542C}, have recently appeared in this ecosystem. However, they are specialised to this particular problem. A general, flexible tool for integrals over products of up to three Bessel functions that is fast on repeated calls, differentiable, and accurate is missing.

Recently, we implemented \pylevin\footnote{\href{https://github.com/rreischke/levin_bessel}{https://github.com/rreischke/levin\_bessel}} \citep{reischke_pylevin_2025}, which computes such integrals with Levin's method. The oscillatory integral becomes the solution of an ordinary differential equation, solved by Chebyshev collocation on adaptively bisected subintervals. In inference, the same integrals are needed many times: the Bessel functions, their arguments, and the integration limits stay fixed while only the rest changes with the model parameters. Previous versions of \pylevin already supported this case by storing the LU factorisation and re-solving it for every new integrand. This paper describes a large update to \pylevin. Its central change is that \pylevin now treats every integral as a fixed quadrature rule. This makes repeated integrals two orders of magnitude faster on CPUs than in previous versions and lets them be evaluated outside \pylevin with \jax on a GPU and with exact derivatives. \Cref{tab:changelog} summarises the main changes.

We structure the paper as follows: \cref{sec:levin} briefly recaps the method, derives the quadrature rules, and explains how they are stored and combined with the integrand spline. \cref{sec:applications} covers the benchmarks, comparisons with other codes, and a GPU example. We summarise in \cref{sec:summary}.

\section{Levin's method in \pylevin as a quadrature rule}
\label{sec:levin}
\begin{table}
\renewcommand{\arraystretch}{1.5}
\centering
\small
\begin{tabular}{p{0.21\textwidth}p{0.34\textwidth}p{0.36\textwidth}}
\toprule
 & Version 1.3 & Version 2 \\
\midrule
\raggedright Repeated calls & \raggedright LU factors stored per subinterval; every call solves again and evaluates the spline at the nodes & \raggedright quadrature rule per integral; for interpolation in $y$, a single dot product with the samples, \cref{eq:sample_weights} \tabularnewline
\raggedright Fast repeated calls at & \raggedright third call (the second stores the LU factors) & \raggedright second call (the first call stores the rules); \code{store\_first\_call=False} restores the old order \tabularnewline
\raggedright Exporting quadrature & \raggedright \dots & \raggedright \code{get\_quadrature()}: nodes, weights, and offsets, e.g., for \jax and thus GPUs and differentiability \tabularnewline
\bottomrule
\end{tabular}
\caption{Most important changes in \pylevin from version 1.3 to version 2. These make repeated calls two orders of magnitude faster on CPUs and allow \jax and GPU support.}
\label{tab:changelog}
\vspace{.1cm}
\end{table}

\subsection{The basics}
Getting right into this, \pylevin solves integrals of the type
\begin{equation}
\label{eq:integral}
I = \int_a^b \dd x\, f(x) \prod_{i=1}^{N}\mathcal{J}_{\ell_i}(k_i x)\,,\qquad N = 1,2,3\,,
\end{equation}
by casting them into a linear system of equations where the non-oscillatory part, $f(x)$, appears as an inhomogeneity (see \cite{reischke_pylevin_2025} for more details). Here, the oscillatory part, $\mathcal{J}_{\ell}(x)$, can be a cylindrical or spherical Bessel function.
The derivatives of Bessel functions are known exactly, so the oscillatory part can be collected in a vector $\bm u(x)$ of $d = 2^N$ products of Bessel functions of orders $\ell_i$ and $\ell_i+1$, which obeys $\bm u' = \mA\,\bm u$ with a known matrix $\mA(x)$. On an interval $[A,B]$, Levin's method solves for a vector $\bm p(x)$ with 
\begin{equation}
    \bm p' + \mA^{\mathrm T}\bm p = (f,0,\dots,0)^{\mathrm T}\quad \text{so that} \quad I_{[A,B]} = \left[\bm p^{\mathrm T}\bm u\right]_A^B\;.
\end{equation}
 Each component $p_i$ is expanded in the first $\ncol$ Chebyshev polynomials with coefficients $c_{(i,m)}$, $m = 0,\dots,\ncol-1$, and the equation is imposed at $\ncol$ Chebyshev nodes $x_j$, including both endpoints. This yields a dense linear system, the Levin collocation,
\begin{equation}
\label{eq:collocation}
\mG\,\bm{c} = \bm{b}\,,\qquad b_{(1,j)} = \frac{B-A}{2}\,f(x_j)\,,\quad b_{(i>1,j)} = 0\,,
\end{equation}
where the matrix $\mG$ contains the Chebyshev polynomials, their derivatives, and $\mA$ at the nodes, and the index pair $(i,j)$ labels the component and the node. The system is solved by LU decomposition (\texttt{GSL}~\cite{galassi_gsl}) and the integral becomes
\begin{equation}
\label{eq:integral_linear}
I_{[A,B]} = \bm{r}^{\mathrm T}\bm{c}\,,\qquad r_{(i,m)} = u_i(B) - (-1)^m\, u_i(A)\,.
\end{equation}
The integral over $[a, b]$ is bisected adaptively. Each piece is computed with $\ncol$ and $\ncol/2$ nodes, and the piece with the largest error estimate is split until the total error is below the required accuracy.

\subsection{Spelling out the quadrature rule}
Since \cref{eq:collocation,eq:integral_linear} are linear in $f$, we write
\begin{equation}
\label{eq:weights}
I_{[A,B]} = \bm r^{\mathrm T}\mG^{-1}\bm b = \sum_{j=1}^{\ncol}\omega_j\, f(x_j),\quad\text{with}\quad
\omega_j = \frac{B-A}{2}\left[\mG^{-\mathrm T}\bm r\right]_{(1,j)}\,.
\end{equation}
On an interval, Levin's method is an $\ncol$-point quadrature rule. The weights depend on the Bessel functions and their argument, but importantly they do not depend on $f$. They follow from the LU factors of $\mG$, which solving \cref{eq:collocation} has already computed. An integral over $[a, b]$, bisected into pieces $q$, is thus
\begin{equation}
\label{eq:rule}
I = \sum_{q}\sum_{j}\omega_{q,j}\, f(x_{q,j}) \equiv \sum_n w_n\, f(x_n)\,.
\end{equation}
We compute the weights piece by piece while bisecting, and we keep the current pieces and their integrals together. When an integral converges, it moves the weights of its final pieces into storage. Bisection discards many pieces, so this adds some extra work in the first call. 

Then, \pylevin takes the integrands as samples $y_a = f(\tilde x_a)$ on a grid $\tilde x_a$, which are interpolated with a cubic spline, either in $y$ or in $\ln y$. In the former case, the spline is linear in the samples, $f(x) = \sum_a y_a\,\phi_a(x)$, with the corresponding cardinal functions $\phi_a$ of the spline. \Cref{eq:rule} then becomes
\begin{equation}
\label{eq:sample_weights}
I = \sum_a W_a\, y_a\,,\qquad W_a = \sum_n w_n\,\phi_a(x_n)\,.
\end{equation}
In practice, we first sum the weights on each spline segment into four moments,
\begin{equation}
M_{sp} = \sum_{x_n\in s} w_n\,(x_n - \tilde x_s)^p    \quad\text{with}\quad p = 0,\dots,3\;,
\end{equation}
 (in $\ln x$ if the spline is built in $\ln x$), and then map these onto the samples to obtain $W_a$. A repeated integral, where only $f$ changes, is the dot product in \cref{eq:sample_weights}.

\subsection{Exporting the quadrature}
\label{sec:export}
Once the bisection is set, the quadrature rule can be exported: \code{get\_quadrature()} returns the nodes $x_n$, the weights $w_n$ and offsets. The rules hold for any integrand with the same limits, $k_i$ and $\ell_i$, and the same assignment of integrands to integrals, so they need to be exported only once. If the new integrand differs strongly from the one used to build the rule, the bisection, and hence the rule required for a given accuracy, may change. We have not encountered this in any cosmological inference setting or in our tests by comparing the exported rule with a fresh \pylevin call at a few points far from the fiducial model (at the edge of the prior). After the rule has been exported, any code can then evaluate the integrals, with the integrand computed exactly at the nodes instead of interpolated:
\begin{lstlisting}
# lp: a pylevin instance after its first integration call
x_n, w_n, offsets = lp.get_quadrature()
# integral of each node
idx = np.repeat(np.arange(len(offsets) - 1), np.diff(offsets))  
result = jax.ops.segment_sum(w_n * f(x_n, idx), idx, num_segments=len(offsets) - 1)
\end{lstlisting}
This makes the integrals differentiable and GPU-ready. For integrands interpolated in $y$ rather than $\ln y$, the rule and the spline combine into a matrix, $\mW = \mathsf{R}\,\Phi$, where $\mathsf{R}$ is the sparse matrix of the rules and $\Phi_{na} = \phi_a(x_n)$. Many integrand sets, for example all walkers of an ensemble sampler, then form a single batched matrix product $\mW\,\mathsf{Y}$. We will use this later in \cref{sec:gpu}.

\section{Applications}
\label{sec:applications}
This section applies \pylevin to several problems in cosmology and compares it with existing codes. The comparisons are not meant to rank these fantastic codes. Each of them was designed for a particular problem and makes choices that suit it, and some of our tests, such as the narrow bins and the top-hat shells, lie outside the configurations for which they were tuned. Instead, we want to show how a single, general method performs across different settings and environments, and how quickly the integrals become fast once the quadrature rules are cached. \pylevin is not specialised to any of these problems and solves any integral of the type in \cref{eq:integral}. We run the other codes with the settings recommended in their documentation and increase their resolution where this improves accuracy, so other settings may change the results. All timings are for repeated calls (apart from Sect. \ref{sec:realcov}).  \Cref{tab:setup} summarises the setups of all comparisons.

\subsection{\pylevin for non-Limber integration}
In this comparison, we compute angular power spectra without the Limber approximation,
\begin{equation}
  C_\ell^{ij} = \frac{2}{\pi}\int \mathrm{d}k\,k^2\, I_\ell^{i,ij}(k)\, I_\ell^{j,ij}(k)\,,\qquad
  I_\ell^{i,ij}(k) = \int \mathrm{d}\chi\,\sqrt{P_{ij}(k,\chi)}\,K_i(\chi)\,j_\ell(k\chi)\,,
\end{equation}
where $P_{ij}$ is the power spectrum of the corresponding tracers and $K_i$ their radial weight. Here, the square root approximates the unequal-time power spectrum by the geometric mean, $P_{ij}(k;\chi_1,\chi_2)\simeq\sqrt{P_{ij}(k,\chi_1)\,P_{ij}(k,\chi_2)}$. We checked that a general $P_{ij}(k;\chi_1,\chi_2)$ can be included at almost the same cost by carrying out the $k$ integral first,
\begin{equation}
  C_\ell^{ij} = \frac{2}{\pi}\int\dd\chi_1\,K_i(\chi_1)\int\dd\chi_2\,K_j(\chi_2)\int\dd k\,k^2\,P_{ij}(k;\chi_1,\chi_2)\,j_\ell(k\chi_1)\,j_\ell(k\chi_2)\,,
\end{equation}
whose inner integral is of the form of \cref{eq:integral} with $N=2$. We report the largest pair-normalised error,
\begin{equation}
\label{eq:epsilon}
  \varepsilon_\ell = \max_{\,i,\,j}\,\frac{|C_\ell^{ij}-C_\ell^{ij,\mathrm{ref}}|}{\sqrt{C_\ell^{ii,\mathrm{ref}}\,C_\ell^{jj,\mathrm{ref}}}}
\end{equation}
(not to be confused with the ellipticity dispersion $\sigma_\epsilon$ below), or a Gaussian $\Delta\chi^2$
\begin{equation}
\label{eq:chi2}
  \Delta\chi^2 = \sum_{\ell} f_\mathrm{sky}\,\frac{2\ell+1}{2}\,
  \mathrm{Tr}\!\left[\left(\tilde{\mathsf{C}}_\ell^{-1}\,\Delta\mathsf{C}_\ell\right)^2\right]\,,
\end{equation}
with $\Delta\mathsf{C}_\ell = \mathsf{C}_\ell - \mathsf{C}_\ell^\mathrm{ref}$,
$\tilde{\mathsf{C}}_\ell = \mathsf{C}_\ell^\mathrm{ref} + \mathsf{N}$, with $N_{ij}=\delta_{ij}\,\sigma_i^2/\bar n_i$, where $\bar n_i$ is the number density in bin $i$, $\sigma_i^2 = 1$ for clustering and $\sigma_i^2 = \sigma_\epsilon^2/2$ for cosmic shear, with the total ellipticity dispersion $\sigma_\epsilon$. We benchmark all settings using direct Simpson integration, whose results change by less than $10^{-8}$ when the grid spacing is halved. \Cref{tab:setup} lists the bins, multipoles, noise, sky fraction, and number density of each test.

\begin{table}
\renewcommand{\arraystretch}{1.3}
\centering
\small
\begin{tabular}{p{0.14\textwidth}p{0.35\textwidth}p{0.21\textwidth}p{0.16\textwidth}}
\toprule
Test & Tracers and bins & Multipoles or scales & Noise \\
\midrule
\raggedright Scaling, \cref{fig:scaling} & \raggedright one Gaussian bin ($z=1$, $\sigma_z = 0.15$); two or five LSST-like lens bins & \raggedright $n_\ell = 8$--64, log-spaced in $2\le\ell\le200$ & \raggedright shot noise \tabularnewline
\raggedright Bin width, \cref{fig:binwidth} & \raggedright one Gaussian bin at $z=1$, $\sigma_\chi \ge 25\,\mathrm{Mpc}$ & \raggedright log-spaced in $2\le\ell\le200$ & \raggedright shot noise \tabularnewline
\raggedright N5K, \cref{fig:n5k} & \raggedright ten clustering and five cosmic-shear bins of N5K \citep{leonard_2023}; full, half, and quarter width & \raggedright 103, log-spaced in $2\le\ell\le2000$ & \raggedright N5K \tabularnewline
\raggedright \texttt{GLASS}, \cref{fig:glass} & \raggedright 30 top-hat shells out to $z=3$, projected onto an LSST Y10-like $3\times2$pt data vector & \raggedright $20\le\ell\le2000$; clustering cut at $k_\mathrm{max}=0.3\,h\,\mathrm{Mpc}^{-1}$ & \raggedright SRD Y10 \tabularnewline
\raggedright Real-space covariance, \cref{fig:realcov} & \raggedright ten lens bins of N5K and six equally populated source bins of the SRD Y10 distribution & \raggedright 26 $\theta$ bins in $2.5$--$900\,\mathrm{arcmin}$ & \raggedright as in N5K \tabularnewline
\bottomrule
\end{tabular}
\caption{Setup of the tests in \cref{sec:applications}. The scaling and bin-width tests use $f_\mathrm{sky} = 0.4$ and a total number density of $40\,\mathrm{arcmin}^{-2}$.}
\label{tab:setup}
\end{table} 
All CPU timings in this section, including the \texttt{GLASS}, covariance, and \hankl comparisons, are measured on an Apple M3: we run each code 50 times and report the median. Only the inference example in \cref{sec:gpu} runs on a GPU. 
Note that the integrals in all tests can be moved to a GPU in the same way, as shown in \cref{sec:gpu}. This requires only the code block in \cref{sec:export}; most of the work is moving the rest of the model, that is, the cosmological computations, into \jax.

\subsubsection{Baseline tests}
\label{sec:baseline}
We use $n_\ell = 8$ to 64 multipoles, logarithmically spaced in $2\le\ell\le200$, and three bin configurations: one Gaussian $n(z)$ centred at $z=1$ with $\sigma_z = 0.15$, and two and five LSST-like lens bins of equal width. The kernels are tabulated on a uniform grid in $\chi$. Each code is set up once at the fiducial cosmology, $\Omega_\mathrm{c} = 0.27$, $\Omega_\mathrm{b} = 0.045$, $h = 0.67$, $\sigma_8 = 0.81$, and $n_\mathrm{s} = 0.96$. We then time and score it at a cosmology with all parameters shifted by 10\%, mimicking repeated evaluation during inference. All codes use the same $\chi(z)$, $H(z)$, and $D(z)$, taken from \texttt{Blast.jl}, and the same $P(k,z)$ (here: matter with a linear bias) from \texttt{CAMB} \citep{lewis_camb_2000}.

\begin{figure}
    \centering
    \includegraphics[width=0.98\textwidth]{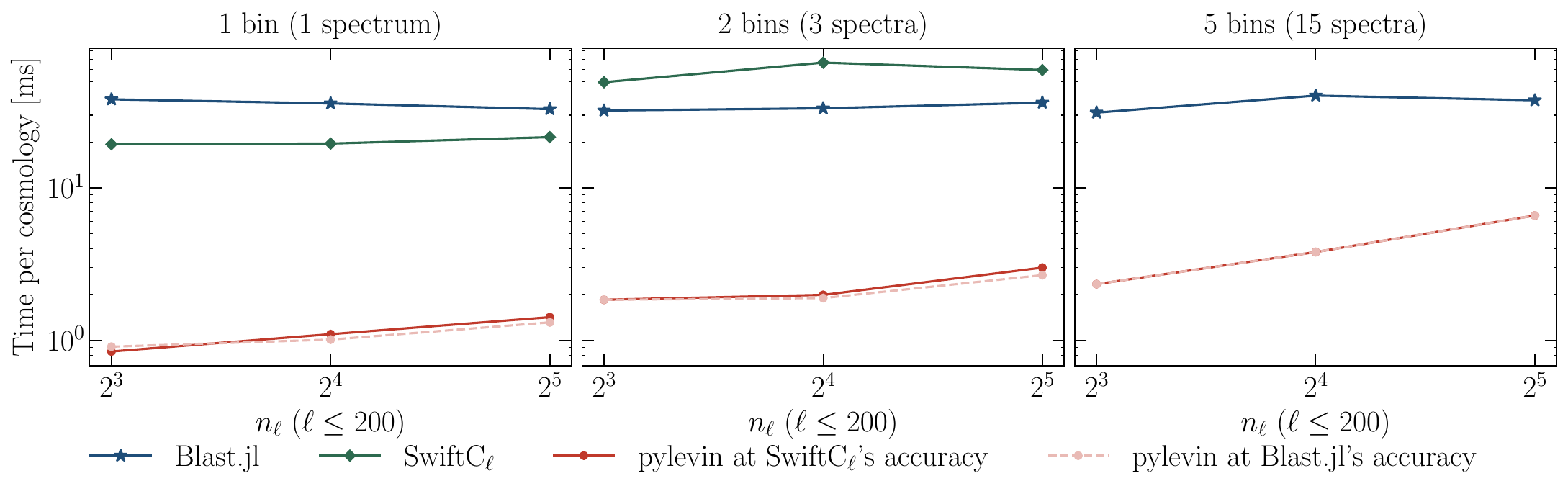}
    \caption{Time per cosmology against the number of multipoles $n_\ell$, log-spaced in $2 \leq \ell \leq 200$, for one Gaussian bin ($z = 1$, $\sigma_z = 0.15$) and for two and five LSST-like lens bins. \pylevin is shown at the accuracy of each of the other two codes.}
    \label{fig:scaling}
\end{figure}

\Cref{fig:scaling} shows how runtime scales with the number of multipoles $n_\ell$ and the number of tomographic bins $n_\mathrm{tomo}$, with \pylevin set to the accuracy of the other two codes. \texttt{Blast.jl} evaluates $C_\ell$ at its own Chebyshev nodes in $\ell$, on a fixed radial grid, and interpolates to the requested multipoles. Its cost, about 25\,ms, is therefore nearly independent of both $n_\ell$ and $n_\mathrm{tomo}$. The cost of \texttt{SwiftC}$_\ell$ depends only weakly on $n_\ell$ but grows with $n_\mathrm{tomo}$, from about 30\,ms for one bin to 340--500\,ms for five. The cost of \pylevin increases with both, though less than linearly over the range shown: it takes between 0.9 and 19\,ms and is the fastest code in all cases considered. 

\begin{figure}
    \centering
\includegraphics[width=1\textwidth]{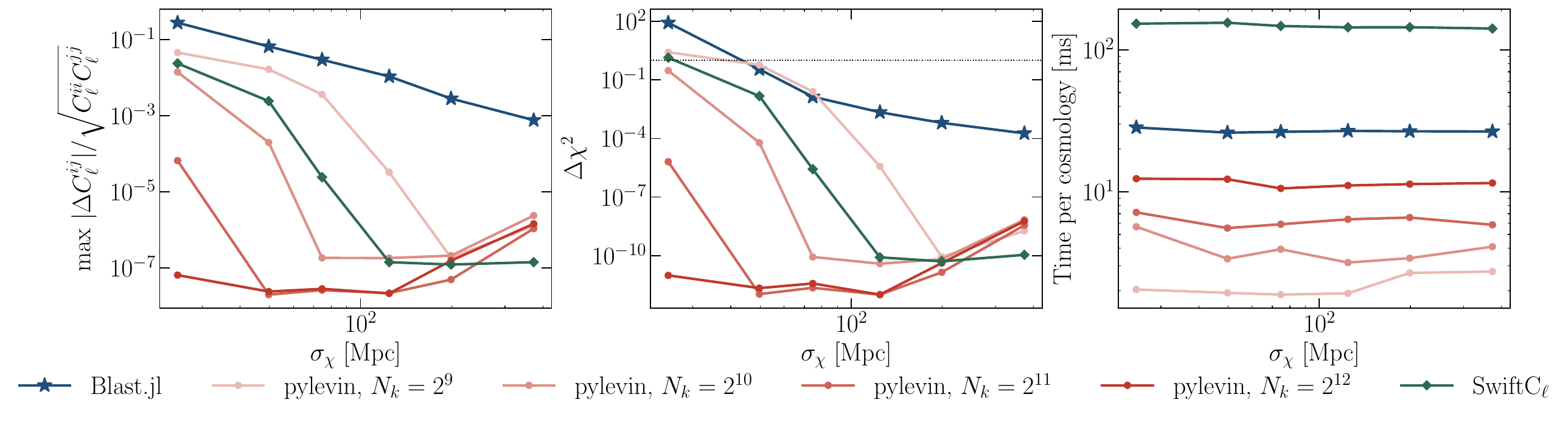}
    \caption{Accuracy and cost against the comoving width $\sigma_\chi$ of a single Gaussian bin at $z = 1$. Lines show \pylevin at Levin tolerance $10^{-4}$ for
several $N_k$,  compared with \texttt{Blast.jl} and  \texttt{SwiftC}$_\ell$.}
\vspace{.3cm}
\label{fig:binwidth}
\end{figure}

Next, we change the comoving width, $\sigma_\chi$, of a single Gaussian bin at $z = 1$. The transforms $I_\ell(k)$ then remain non-negligible, and oscillate, out to $k \sim 1/\sigma_\chi$, so \pylevin and \texttt{SwiftC}$_\ell$ need a finer $k$ grid as the bin narrows. \Cref{fig:binwidth} shows the largest pair-normalised error, the $\Delta\chi^2$ and the run time. With $N_k = 2^{12}$, \pylevin keeps $\max_\ell\varepsilon_\ell$ below about $10^{-6}$ for all widths down to $\sigma_\chi = 25$\,Mpc at around $11$\,ms. With $N_k = 2^{10}$, it reaches a similar accuracy down to $\sigma_\chi \approx 75$\,Mpc at around $4$\,ms. \texttt{Blast.jl} has a constant cost, but its fixed $\chi$ grid cannot resolve narrow kernels: its error grows steadily from $\max_\ell\varepsilon_\ell \approx 10^{-3}$ for broad bins to $0.3$ for the narrowest one, where $\Delta\chi^2 \approx 90$. \texttt{SwiftC}$_\ell$ matches the accuracy of \pylevin for $\sigma_\chi \gtrsim 120$\,Mpc, but in the settings used here its error rises to $\max_\ell\varepsilon_\ell \approx 2\times10^{-2}$ for the narrowest bin, at a constant cost of about 200\,ms.

\subsubsection{Rerunning the N5K challenge}

\begin{figure}
    \centering
    \includegraphics[width=\textwidth]{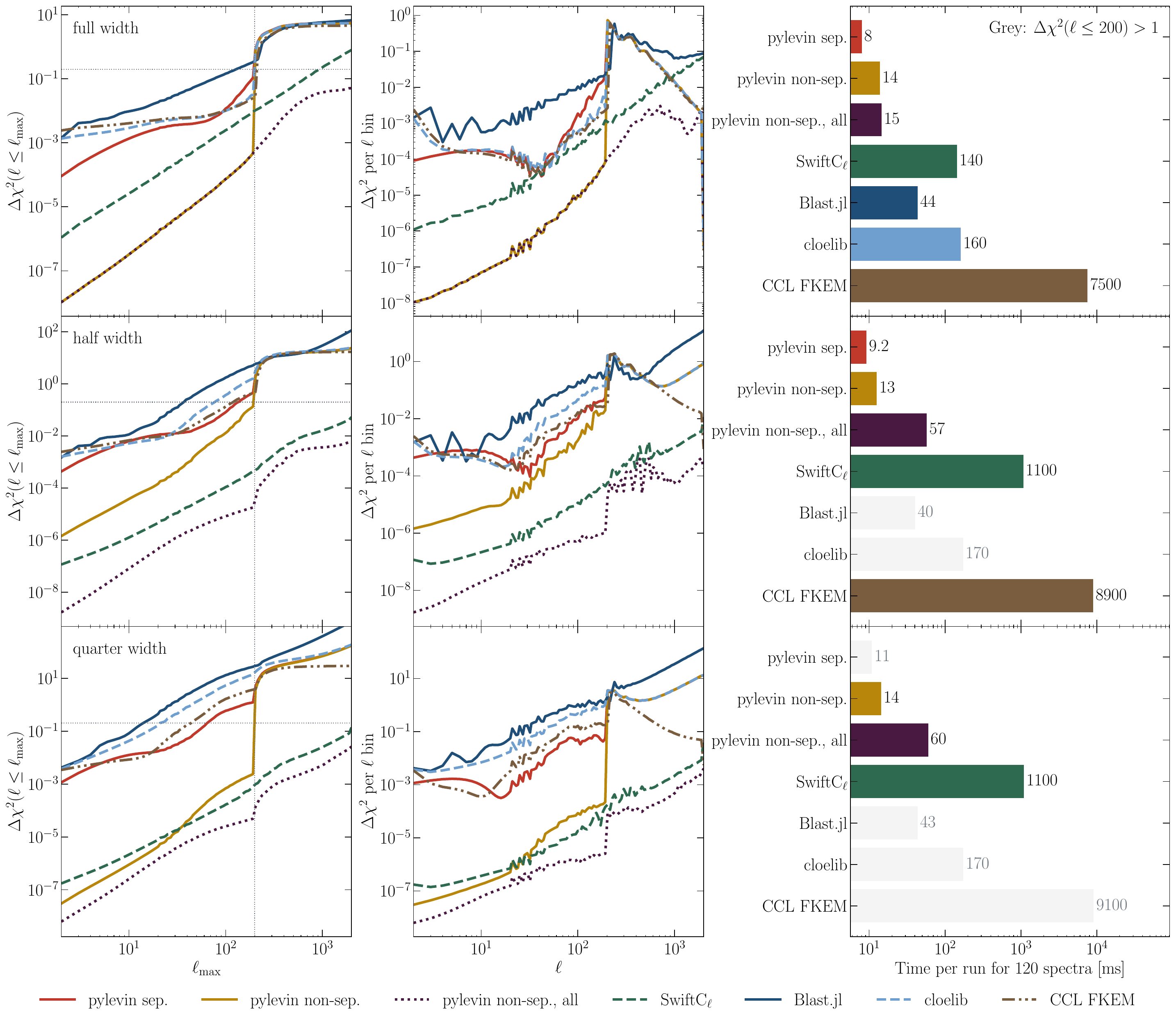}
    \caption{Results of the N5K rerun with different bin widths (by row). Each row shows the cumulative and differential $\Delta\chi^2$ (left and centre) and the run times. Codes (settings) with a cumulative $\Delta\chi^2 > 1$ below $\ell = 200$ are considered to fail and are greyed out.}
    \label{fig:n5k}
\end{figure}

We run all codes on the N5K challenge \citep{leonard_2023}, comprising ten photometric galaxy clustering bins and five cosmic-shear bins evaluated at 103 logarithmically spaced multipoles between $\ell = 2$ and $2000$. We again assess accuracy using \cref{eq:chi2}. We investigate three cases: the default N5K bins (`full width') and versions whose redshift distributions are half and a quarter as wide since non-Limber effects are larger in those cases.
The results are shown in \cref{fig:n5k} and distinguish between the following methods.

\paragraph{pylevin sep.} This work and \cite{reischke_pylevin_2025}. The non-Limber part uses $D^2(z)P_\mathrm{lin}(k,0)$, corrected by the difference between the Limber spectra and the nonlinear and separable power spectra, as in the FKEM method \citep{fang_beyond_2020}. Non-Limber up to $\ell = 200$ and Limber above.
\paragraph{pylevin non-sep.} As `pylevin sep.', but the scale-dependent growth of the nonlinear power spectrum, $\sqrt{P_\mathrm{nl}(k,z)/P_\mathrm{nl}(k,0)}$, is expanded in a low-rank sum (rank 4 at full width, about 10 for the narrower bins), each term adding one Bessel transform, and unequal times use the geometric mean.
\paragraph{pylevin non-sep., all.} As `pylevin non-sep.', but non-Limber at every multipole up to $\ell = 2000$.
\paragraph{SwiftC$_\ell$.} \texttt{SwiftC}$_\ell$ \citep{2026JCAP...01..043R} is non-Limber at every multipole and does not assume separable growth. It uses FFTLog with a fast Fourier transform (FFT) size of $N_\mathrm{FFT} = 512$, 200 interpolation points, and $N_k = 301$ at full width, and with $N_\mathrm{FFT} = 2048$, 150 interpolation points, and $N_k = 1001$ for the narrower bins. The $k$ integral uses the trapezoidal rule in linear $k$ up to $50\,\mathrm{Mpc}^{-1}$.
\paragraph{Blast.jl.} \texttt{Blast.jl} \citep{chiarenza_blast_2024, 2026OJAp....972542C} uses its precomputed $\tilde T$ tensors. It computes the non-Limber spectra at the 22 Chebyshev nodes below $\ell \approx 200$ and interpolates them onto the requested multipoles; above that, it uses Limber. It does not assume separable growth.
\paragraph{cloelib.} \texttt{cloelib} \citep{2026arXiv260523839B} is essentially the same as \texttt{Blast.jl} but embedded in the \texttt{cloe} ecosystem.
\paragraph{CCL FKEM.} The FKEM method \citep{fang_beyond_2020} as implemented in \ccl \citep{chisari_core_2019}, using FFTLog and assuming separable growth in the non-Limber regime.
\vspace{.3cm}

All \pylevin entries store a cosmology-independent kernel basis, as described for the \texttt{GLASS} shells in \cref{sec:glass}. As in the baseline tests, timings are the median of 50 repeated calls after the initial setup. We consider a setting to fail if $\Delta\chi^2(\ell\le 200) > 1$ and grey it out. This is more lenient than the original N5K requirement of $\Delta\chi^2 < 0.2$.
\Cref{fig:n5k} shows the cumulative $\Delta\chi^2$ (left), its contribution per multipole bin (middle), and the run time (right). For the fiducial N5K settings (full width), \pylevin performs best and also meets the stricter N5K requirement of $\Delta\chi^2 < 0.2$ up to $\ell = 200$. It is 3--6 times faster than the second fastest method (\texttt{Blast.jl}). Above $\ell = 200$, switching to Limber raises the cumulative $\Delta\chi^2$ above unity for every code that does so, so even the full-width case requires non-Limber spectra at higher multipoles to avoid biases. Even when computing non-Limber spectra over the full multipole range, \pylevin is still faster than the other methods. \texttt{SwiftC}$_\ell$, which is non-Limber at every multipole, is the second-most accurate code over the full range, at about 140\,ms. Narrowing the redshift bins by a factor of two (second row) or four (third row) makes the situation worse for the other codes. At half width, \texttt{Blast.jl} and \texttt{cloelib} fail the criterion below $\ell = 200$, and \texttt{SwiftC}$_\ell$ slows to about 1.1\,s. At quarter width, the separable approximation fails as well, and only the non-separable \pylevin variants and \texttt{SwiftC}$_\ell$ pass; the full non-Limber calculation takes \pylevin about 60\,ms. The FKEM implementation in \ccl meets the pass criterion at full and half width but not at quarter width. With run times of about 10\,s, it is more than two orders of magnitude slower than \pylevin. For the configurations tested here, \pylevin is both faster and more accurate than the other codes. \Cref{sec:fast} discusses the source of this difference and where the other approaches have advantages.

\subsubsection{GLASS shells}
\label{sec:glass}
\texttt{GLASS}-type \cite{tessore_glass_2023} shells are a demanding test for non-Limber codes. The sharp edges of top-hat shells make their Bessel transforms oscillate in $k$, and neighbouring shells are strongly correlated. We mimic the radial discretisation with 30 top-hat matter shells, equally spaced in comoving distance out to $z=3$ with a uniform weight in redshift within each shell. The remaining setup is as for the N5K challenge. We do not run \texttt{cloelib} here, since it shares the radial grid of \texttt{Blast.jl} and would behave the same way. As a reference, we run \pylevin at $N_k = 16\,385$ with a tolerance of $10^{-5}$. An independent brute-force quadrature with \texttt{scipy} Bessel functions converges to it as its $k$ grid is refined, and agrees to $10^{-4}$ for neighbouring shells. Lastly, we project the shell spectra onto a data vector of cosmic shear, galaxy clustering, and galaxy--galaxy lensing ($3\times2$pt) for LSST year 10 (Y10), as specified in the Science Requirements Document \citep[SRD][]{mandelbaum_2018}, using the weights \texttt{GLASS} uses to build its observables from the shells.

\begin{figure}
  \centering
  \includegraphics[width=\textwidth]{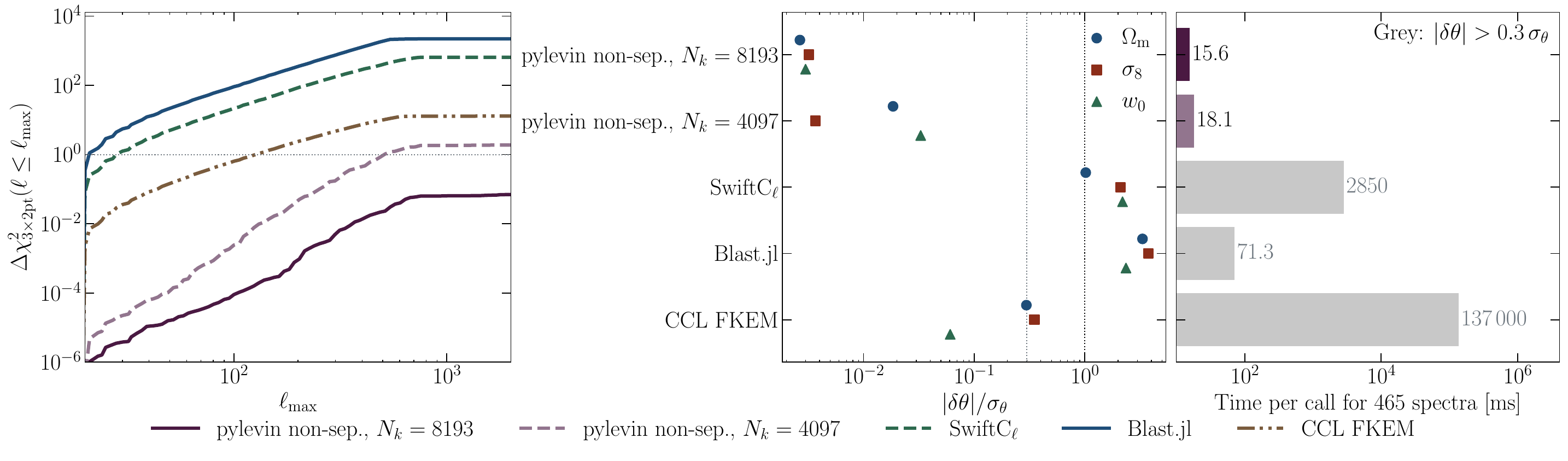}
  \caption{\textit{Left}: cumulative $\Delta\chi^2(\ell \le \ell_\mathrm{max})$ of the $3\times2$pt data vector, including shape and shot noise; the dotted line marks $\Delta\chi^2 = 1$. \textit{Middle}: biases of $\Omega_\mathrm{m}$, $\sigma_8$, and $w_0$ in units of their marginal $1\sigma$ errors, from a Fisher estimate marginalising only over the galaxy bias, which makes the biases upper bounds. The dotted lines mark $0.3\sigma$ and $1\sigma$. \textit{Right}: wall-clock time per call for all spectra. Grey bars indicate a bias above $0.3\sigma$ in at least one parameter.}
  \label{fig:glass}
\end{figure}

For repeated calls, we store a cosmology-independent kernel basis, in the spirit of \texttt{Blast.jl}. The shells are fixed in comoving distance, and on each shell the product of the kernel $H(z)/c$ and the growth $g(k,\chi)=\sqrt{P(k,\chi)/P(k,0)}$ is expanded in Legendre polynomials $\mathcal{L}_m$ of the shell coordinate up to degree two, with coefficients $c_{im}(k)$. The angular spectra then read
\begin{equation}
    C_{ij}(\ell) = \frac{2}{\pi}\int \mathrm{d}k\,k^2 P(k,0) \sum_{mn} c_{im}(k)\,c_{jn}(k)\,I_{im}(\ell,k)\,I_{jn}(\ell,k)\;,
\end{equation}
where the Bessel transforms of the bare polynomials, $I_{im}(\ell,k)$, depend only on the shell edges. Relative to the fiducial power spectrum, the cosmology-dependent part of the integrand is smooth in $k$, and only $I_{im}I_{jn}$ oscillates. We therefore represent the smooth part as a cubic spline in $\ln k$ through about 110 adaptive nodes and compute the $k$ integral against each spline basis function once during setup. A call evaluates the coefficients at these nodes and performs a single tensor contraction, so its cost does not depend on $N_k$.

To test reuse, we set up the basis once at the fiducial cosmology and compare calls at other cosmologies with a fresh \pylevin computation at each, at $N_k = 4097$. Increasing $A_\mathrm{s}$ by 25 per cent with $n_\mathrm{s} = 0.93$, or setting $w_0 = -0.8$, shifts the spectra by up to $\Delta\chi^2 = 6\times10^4$, but leaves the reuse error at the fiducial level, $\Delta\chi^2_{3\times2\mathrm{pt}} \approx 2\times10^{-6}$. Changing $\Omega_\mathrm{m}$ to 0.28 or 0.35, or $h$ to 0.62 or 0.72, moves the baryon acoustic oscillations (BAO) relative to the fixed nodes and raises the error to at most $\Delta\chi^2_{3\times2\mathrm{pt}} = 5\times10^{-3}$, still well below the resolution error of the $k$ grid. Carrying out the $k$ integral on the grid at every call removes this error, at 0.2--1\,s per call.

\Cref{fig:glass} shows the results of the outlined exercise. With $N_k = 8193$, \pylevin reaches $\Delta\chi^2 = 0.07$ over $20 \le \ell \le 2000$ and biases all three cosmological parameters by at most $0.003\sigma$, at $16\,\mathrm{ms}$ per repeated call after a one-time setup. Halving the resolution to $N_k = 4097$ still gives biases below $0.03\sigma$ at a similar cost, although $\Delta\chi^2$ rises to about 2. At the settings we tested, none of the other codes keeps all three biases below $0.3\sigma$. This is expected, since narrow top-hat shells lie outside the problems they were designed for: The accuracy of \ccl is limited by the separable growth approximation in the non-Limber part, and a call takes four orders of magnitude longer. \texttt{SwiftC}$_\ell$ gives biases of 1--$2\sigma$ at $3\,\mathrm{s}$ per call in the most accurate settings we tested (compare \cref{fig:n5k} for the narrower bins). \texttt{Blast.jl} yields biases of 2.4--$3.8\sigma$ at $71\,\mathrm{ms}$, because its $55\,\mathrm{Mpc}$ grid in $\chi$ cannot resolve narrow shells with sharp edges. 
\begin{figure}
  \centering
  \includegraphics[width=\textwidth]{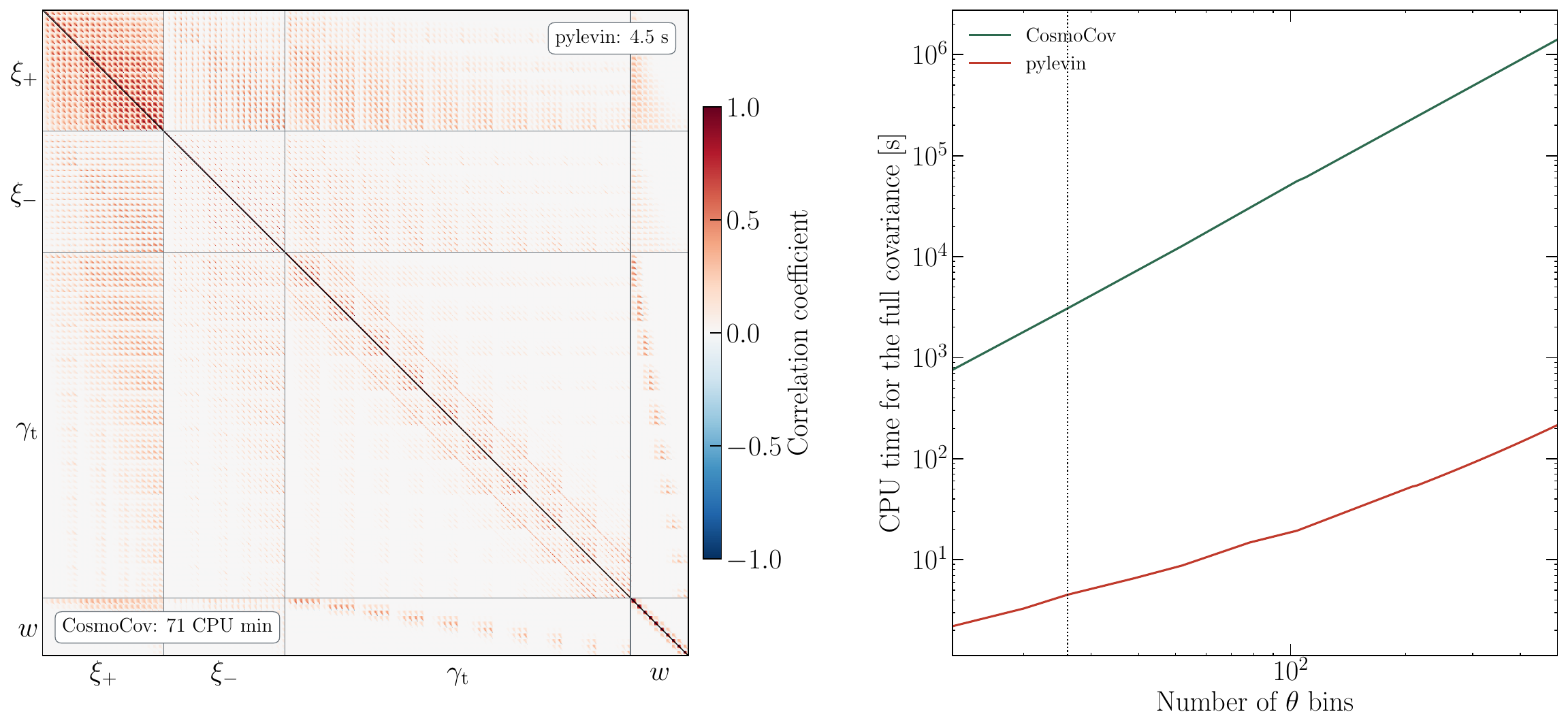}
  \caption{\emph{Left}: correlation matrix of the Gaussian real-space $3\times2$pt covariance of the N5K-like survey computed with \pylevin (upper triangle) and \texttt{CosmoCov} (lower triangle). The labels give the CPU time for the whole matrix. \emph{Right}: CPU time for the whole covariance against the number of $\theta$ bins. The dotted line marks the number of bins for the left-hand-side setting.}
  \label{fig:realcov}
\end{figure}

\subsection{Real-space covariance of a tomographic $3\times2$pt survey}
\label{sec:realcov}

Next, we compute the Gaussian real-space covariance of an N5K-like survey: the ten lens bins of N5K and six equally populated source bins of the LSST SRD Y10 distribution, with $\xi_\pm$, $\gamma_\mathrm{t}$, and $w$ in 26 logarithmic bins over $2.5$--$900\,\mathrm{arcmin}$. In the flat-sky approximation each block is
\begin{equation}
  I_{\mu\nu}(i,j)=\int_0^\infty\ell\,\mathrm{d}\ell\,X(\ell)\,\bar{\mathrm{J}}_\mu(\ell;i)\,\bar{\mathrm{J}}_\nu(\ell;j)\,,
\end{equation}
where $X$ is the product of two $C_\ell$ and $\bar{\mathrm{J}}_\mu$ is $\mathrm{J}_\mu$ averaged over the bin's area. The covariance is $I/(2\pi A)$, with the survey area $A = 4\pi f_\mathrm{sky}$, plus a pure-noise diagonal. \texttt{CosmoCov} evaluates every block separately with 2D-FFTLog \cite{fang_2020}, at its default settings. In \pylevin we write $\bar{\mathrm{J}}_\mu$ in closed form via its bin edges \cite{reischke_onecovariance_2025} and compute the resulting double-Bessel integrals with Levin's method. Because $I$ is linear in $X$, the Levin rules for each of the ten pairs of statistics are built once, on that pair's first block, and folded into one matrix acting on $X(\ell)$.

Against a brute-force quadrature on 50 blocks, the largest error relative to $\sqrt{\mathrm{Cov}_{ii}\mathrm{Cov}_{jj}}$ is $\times10^{-6}$ for \pylevin and $\times10^{-5}$ for \texttt{CosmoCov}. The correlation matrices are indistinguishable (\cref{fig:realcov}, left). \pylevin needs $4.5$\,s on a single core for the full covariance, $4.3$\,s to set up the quadrature rules and $0.21$\,s for the evaluation. \texttt{CosmoCov} needs 71\,min of CPU time, spread over independent blocks that parallelise almost perfectly. In CPU time, \pylevin is thus about $10^3$ times faster. Since its output is also linear in $X$, \texttt{CosmoCov} could, in principle, be precomputed the same way, but the fixed grid sizes of FFTLog make it take longer than in \pylevin.
The gap widens with the number of angular bins (\cref{fig:realcov}, right). In \texttt{CosmoCov}, the 2D-FFTLog grid size grows with $n_\theta$, so the cost per block grows roughly as $n_\theta^2$. The setup of \pylevin grows linearly with $n_\theta$, and only its evaluation is quadratic.

\begin{figure}
    \centering
    \includegraphics[width=0.97\linewidth]{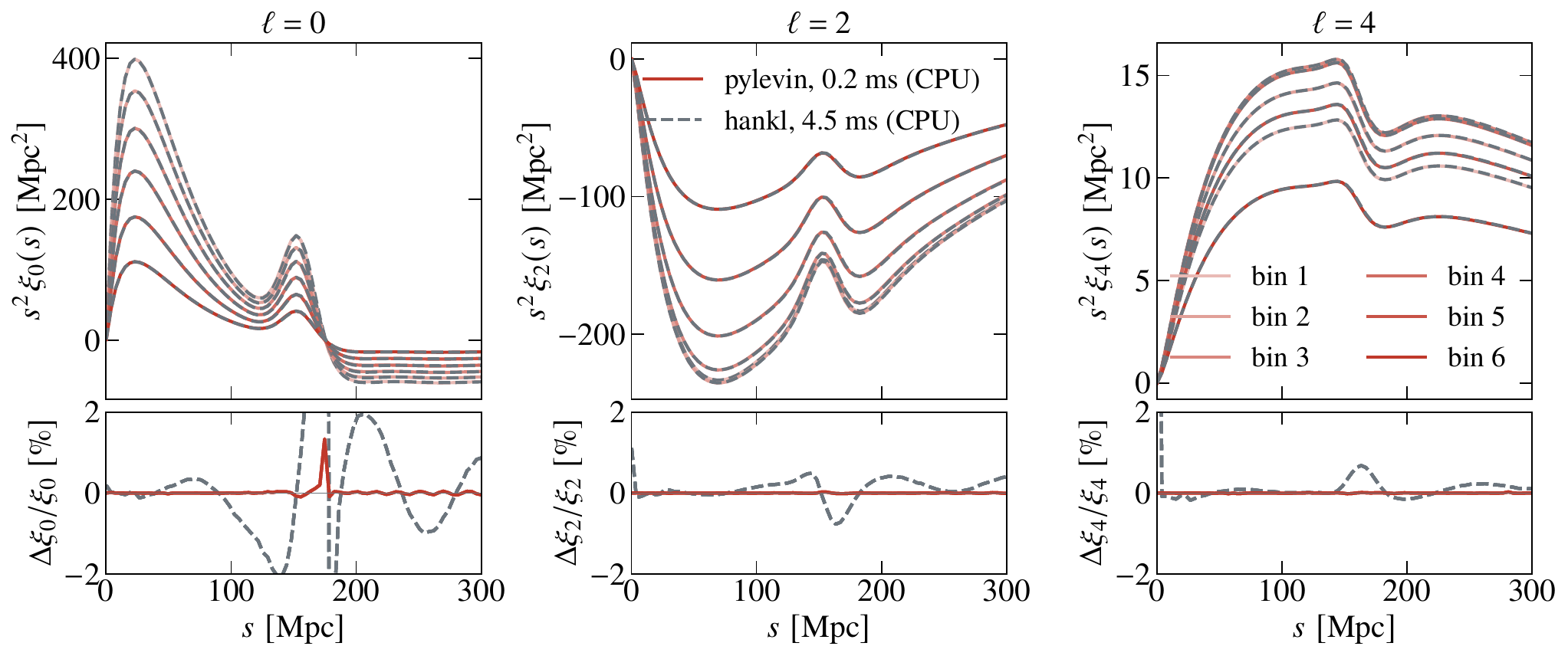}
    \caption{Correlation-function multipoles calculated with \pylevin (red) and \texttt{hankl} (grey, dashed) at six redshifts. The bottom panels show the relative difference to a brute-force quadrature. For \texttt{hankl}, it is driven by the number of FFTLog points, $N_k = 2^{10}$. The spike in $\xi_0$ near $s \approx 175$\,Mpc occurs where $\xi_0$ crosses zero. The times in the legend are per cosmology for all 1440 integrals on an Apple M3.}
    \label{fig:corr_hankl}
\end{figure}

\subsection{A GPU example}
\label{sec:gpu}
As an example\footnote{The example is available in the tutorials on \href{https://colab.research.google.com/github/rreischke/levin_bessel/blob/main/tutorial/levin_colab_cosmology_chain.ipynb}{colab via GitHub}.} on a GPU, we compute the redshift-space multipoles in the linear model using a \jax implementation of the Eisenstein and Hu \cite{eisenstein_hu_1998} power spectrum at six redshifts between 0 and 1.5 and 80 linearly spaced separations between 0.2 and 300\,Mpc, at the fiducial cosmology of \cref{sec:baseline}.
With linear bias $b$ and growth rate $f_\mathrm{g}=\dd\ln D/\dd\ln a$, the Kaiser model
\citep{kaiser_1987} gives the multipoles
\begin{align}
  P_0(k,z) &= \left(b^2 + \frac{2}{3}bf_\mathrm{g} + \frac{1}{5}f_\mathrm{g}^2\right) P_\mathrm{lin}(k,z), \nonumber\\
  P_2(k,z) &= \left(\frac{4}{3}bf_\mathrm{g} + \frac{4}{7}f_\mathrm{g}^2\right) P_\mathrm{lin}(k,z), \label{eq:kaiser}\\
  P_4(k,z) &= \frac{8}{35}f_\mathrm{g}^2\, P_\mathrm{lin}(k,z), \nonumber
\end{align}
with fiducial $b=2$, the same at all redshifts. The correlation-function
multipoles are
\begin{equation}
\label{eq:xil}
  \xi_\ell(s, z) = \frac{\mathrm{i}^\ell}{2\pi^2}\int_{k_\mathrm{min}}^{k_\mathrm{max}}\mathrm{d}k\, k^2 P_\ell(k, z)\, j_\ell(ks)\,,
\end{equation}
for $\ell = 0, 2, 4$. The full model is one \code{jax.jit}-compiled function. Its batched version comes from \code{jax.vmap}, and \code{jax.jacfwd} gives its Jacobian. In \cref{fig:corr_hankl}, we show the results at the fiducial cosmology from \pylevin and \hankl, along with their residuals relative to a brute-force quadrature. On the Apple M3, a repeated \pylevin call takes 0.2\,ms for all 1440 integrals, and \hankl takes 4.5\,ms with $N_k = 2^{10}$. This discretisation causes the larger residuals of \hankl, of up to 2 per cent around the BAO peak. Reducing them below 1 per cent requires $N_k = 2^{13}$, which makes \hankl about ten times slower. On a CPU, \pylevin is thus 10--100 times faster than \hankl and more accurate.
After the initial call, we can export the quadrature in the spirit of \cref{eq:sample_weights} and move it into \jax:
\begin{lstlisting}
# F_fid: samples k^2 P_l(k, z) at the fiducial cosmology, shape (n_k, n_integrands)
# idx: integrand of each integral
# first call at the fiducial cosmology: bisect and store the rules
lp = pylevin(type=0, x=k, integrand=F_fid, logx=True, logy=False, nthread=n_threads, diagonal=True)
lp.set_levin(n_col_in=8, maximum_number_bisections_in=32, relative_accuracy_in=1e-3, super_accurate=True, verbose=False)
lp.levin_integrate_bessel_single(k_min, k_max, s, ell, result, integrand=idx)

# export: I_p = sum_j w_j F(x_j), integral p uses nodes offsets[p]:offsets[p+1]
x, w, offsets = lp.get_quadrature()
p = np.repeat(np.arange(len(offsets) - 1), np.diff(offsets))

# fold in the integrand spline, which is linear in the samples F_m
S = CubicSpline(np.log(k), np.eye(len(k)))(np.log(x)) * ((x >= k[0]) & (x <= k[-1]))[:, None]
W = np.zeros((len(offsets) - 1, len(k)))
np.add.at(W, p, w[:, None] * S)     # W_pm = sum_j w_j S_m(x_j)

# any new cosmology: k^2 P_l on the same grid k (P_l_new: Kaiser multipoles),
# then apply W with one matrix product, e.g. in jax
F_new = k[:, None]**2 * P_l_new
# integrals: xi_l up to the factor i^l/(2 pi^2)
integrals = jnp.einsum("pk,kp->p", W, F_new[:, idx])
\end{lstlisting}
Once the quadrature is exported, the code never uses \pylevin again. On a CPU, one can also work directly with \pylevin and its \texttt{update\_integrand} function. In general, however, \pylevin is meant to build the quadrature for a given integral, which the user then reuses as needed.

\begin{figure}
    \centering
    \includegraphics[width=0.97\linewidth]{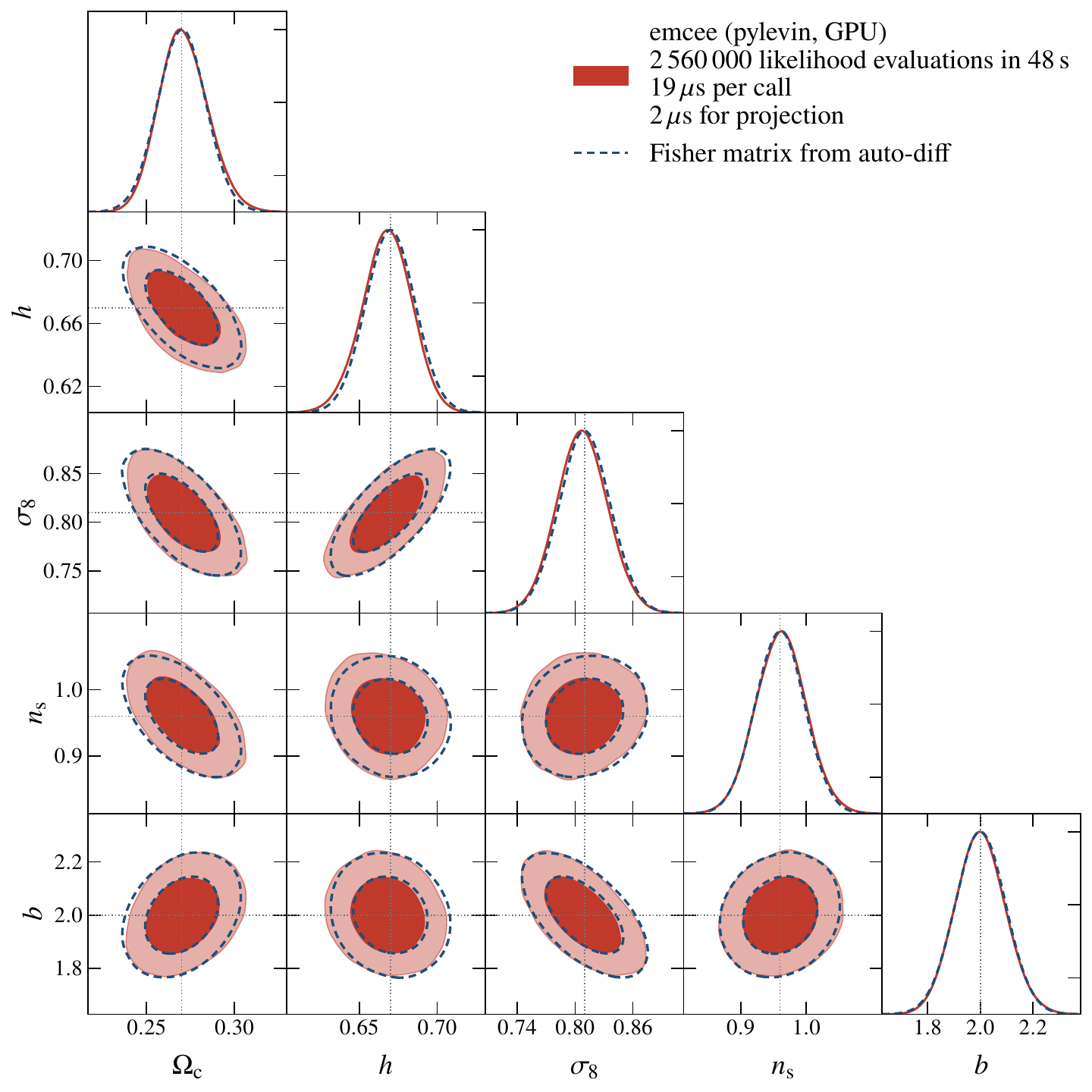}
    \caption{Posterior of $(\Omega_\mathrm{c}, h, \sigma_8, n_\mathrm{s}, b)$ for the redshift-space multipoles, sampled with \texttt{emcee} on an NVIDIA L4 on Google Colab (filled red contours, 68 and 95 per cent credible regions). The dashed lines show the Gaussian approximation from the Fisher matrix, computed with automatic differentiation. Dotted lines mark the fiducial values.}
    \label{fig:contour}
\end{figure}

Next, we create a noise-free data vector at the fiducial cosmology, using $\ell=0,2,4$ at all six redshifts and separations between 30 and 160\,Mpc (630 data points), with a diagonal covariance and an overall signal-to-noise ratio of 130, chosen for illustration. We sample $\Omega_\mathrm{c}$, $h$, $\sigma_8$, $n_\mathrm{s}$, and $b$ with flat priors, $\Omega_\mathrm{c}\in[0.15,0.5]$, $h\in[0.5,1]$, $\sigma_8\in[0.6,1]$, $n_\mathrm{s}\in[0.8,1.2]$ and $b\in[1,3]$, using \texttt{emcee} \citep{foreman-mackey_emcee_2013} with 512 walkers and 5000 steps. Since the quadrature of \pylevin and the model are fully vectorised, all walkers are evaluated in parallel. \Cref{fig:contour} shows the resulting contours. The chain of 2\,560\,000 likelihood evaluations ran in 48\,s on an NVIDIA L4, or about $19\,\mu$s per evaluation, of which the projection with the exported quadrature takes $2\,\mu$s. For comparison, the same number of evaluations on the CPU of the same Colab instance would take about 31 hours with \ccl power spectra and \hankl, and still about 23 hours with \ccl and \pylevin, since the power spectra then dominate the cost. The differentiability of the likelihood also gives the Fisher matrix at almost no extra cost (dashed lines), which agrees well with the chain. In particular, this amounts to simply calculating the Hessian of the likelihood. The slight differences come from the prior and the non-linearity of the model parameters.

\subsection{Why is \pylevin fast?}
\label{sec:fast}
The speed-up comes from two sources: the problem formulation and caching the quadrature rules. Since every integral in \cref{eq:integral} is linear in $f$, the expensive part of Levin's method, the adaptive bisection and the LU decompositions, depends only on the Bessel functions, their arguments, and the integration limits. These stay fixed during inference and are computed once. Every later call reduces to evaluating the integrand at the nodes and a sparse matrix product. The first call is up to three orders of magnitude more expensive than a cached one, which pays off whenever many cosmologies are evaluated with the same kernels and multipoles.

For angular power spectra separable in time, $P(k,z)\simeq D(z)^2P(k,0)$, the radial-first projection needs only one-dimensional Bessel transforms of the kernels at the requested multipoles. The cost therefore grows with the number of bins and multipoles, but the calculation never involves a general unequal-time $P(k;\chi_1,\chi_2)$. Scale-dependent growth expands into a few separable terms, each adding one transform, and unequal times are treated with the geometric mean. \texttt{Blast.jl} is instead built for a general, non-separable $P(k;\chi_1,\chi_2)$. For every cosmology, it re-expands the power spectrum on a Chebyshev grid in $(k,\chi_1,\chi_2)$ and contracts it with a large precomputed tensor of Bessel integrals. This cost hardly depends on the number of bins or multipoles and is dominated by rebuilding the power-spectrum workspace and reading the tensor from memory. However, its fixed grid in $\chi$ limits the accuracy for narrow kernels (\cref{fig:binwidth,fig:glass}). \texttt{SwiftC}$_\ell$ uses FFTLog, whose cost grows with the number of bins and with the FFT size, and narrow or high-$\ell$ problems need large FFTs.

The same structure carries over to other statistics. For the real-space covariance in \cref{sec:realcov}, the integrals are linear in $X(\ell)$, so the rules for each pair of statistics fold into a single matrix, whereas \texttt{CosmoCov} evaluates a two-dimensional FFT for every block. On a GPU, the cached rule is a fixed matrix, and all walkers of an ensemble sampler are evaluated in one batched product: in \cref{sec:gpu}, the projection takes $2\,\mu$s of the $19\,\mu$s per likelihood evaluation. The contribution of \pylevin is a compact quadrature rule that adapts to each integral without kernel-specific tuning and, once built, can be reused in any code.

The other approaches have their own strengths. \texttt{Blast.jl} and \texttt{SwiftC}$_\ell$ treat a general unequal-time power spectrum directly, while \pylevin uses the geometric mean, and the cost of \texttt{Blast.jl} hardly depends on the number of bins and multipoles.

\subsection{What else does \pylevin offer?}
\label{sec:advantages}
Beyond its speed, \pylevin differs from FFT- and grid-based methods in what it can integrate. We list the most important points.

\paragraph{Finite limits.} FFTLog transforms a function over $[0,\infty)$ on a periodic logarithmic grid \citep{hamilton_2000}, so finite or sharp-edged integrands need windows or tapers. \pylevin integrates over any interval $[a,b]$ directly, so top-hat shells and the bin-averaged Bessel functions of the covariance pose no problem.

\paragraph{No fixed grid.} The arguments $k_i$, the orders $\ell_i$ and the sample points of $f$ can be chosen freely, with no logarithmic spacing, power-law bias or extrapolation beyond the data. Therefore, there is no ringing or aliasing, which limits FFTLog-based methods unless the input is padded or filtered \citep{hamilton_2000, grasshorn_2018}. In \cref{fig:corr_hankl}, the error of \hankl is driven by the number of FFTLog points, while that of \pylevin is set by the requested accuracy.

\paragraph{Adaptive error control.} The bisection places nodes where the integrand needs them, until the requested accuracy is reached. The same settings therefore work for broad and narrow kernels alike (\cref{fig:binwidth}), without tuning the grid for each problem.

\paragraph{Generality.} \pylevin handles products of up to three spherical or cylindrical Bessel functions with arbitrary orders and arguments. Angular power spectra, correlation-function multipoles, and real-space covariances are all special cases of \cref{eq:integral}, as are integrals with three Bessel functions, such as those in projected bispectra. 

\paragraph{Portability and differentiability.} The exported rule is a set of nodes and weights, so it can be evaluated anywhere. Since the integral is linear in $f$, derivatives with respect to any parameter that enters only through $f$ are exact and come for free with automatic differentiation.

\section{Summary}
\label{sec:summary}
In this paper, we present an update of \pylevin, which computes integrals over products of up to three spherical or cylindrical Bessel functions using Levin's method. Since Levin's method is linear in the integrand, each integral becomes a fixed quadrature rule once the bisection is set and the LU factors are computed. \pylevin now builds these rules during the first call and combines them with the spline of the samples, so that a repeated integral with a new integrand is a single dot product or, for many integrands at once, a matrix product. This makes repeated integrals two orders of magnitude faster than in previous versions on CPUs. Furthermore, the rules can be exported with \code{get\_quadrature()} and evaluated in any code, for example in \jax, where the integrals become differentiable, jit-compiled, and GPU-ready. 
To test its accuracy, flexibility, and speed, we compare it with other public codes in different settings and summarise the main findings as follows:
\begin{enumerate}
  \item For non-Limber angular power spectra on the default N5K setup, \pylevin is the most accurate of the codes tested (\texttt{SwiftC}$_\ell$, \texttt{Blast.jl}, \texttt{cloelib}, and \ccl) and meets the original N5K requirement of $\Delta\chi^2 < 0.2$ up to $\ell = 200$. It is 3--6 times faster than the next-fastest code, \texttt{Blast.jl}, and remains faster than the other codes even when it computes non-Limber spectra at all multipoles up to $\ell = 2000$.
  \item As the redshift bins narrow, fixed-grid methods lose accuracy, while \pylevin only needs a finer sampling in $k$. It resolves a single Gaussian bin down to $\sigma_\chi = 25$\,Mpc with a tolerance of $10^{-6}$ in about 10\,ms. In the quarter-width N5K case, it computes the non-Limber spectra over the full multipole range in about 60\,ms.
  \item For 30 \texttt{GLASS}-like top-hat shells projected onto an LSST Y10-like $3\times2$pt data vector, \pylevin biases $\Omega_\mathrm{m}$, $\sigma_8$, and $w_0$ by at most $0.003\sigma$, at 16\,ms per repeated call. None of the other codes keeps all three biases below $0.3\sigma$.
  \item For the Gaussian real-space $3\times2$pt covariance of an N5K-like survey, \pylevin computes the full matrix in 4.5\,s on a single core, against 71\,min for \texttt{CosmoCov}, and the gap widens with the number of angular bins.
  \item For correlation-function multipoles, \pylevin is 10--100 times faster than \hankl on a CPU depending on \hankl accuracy settings.
  \item On a single NVIDIA L4 GPU, an \texttt{emcee} chain of 2\,560\,000 likelihood evaluations of redshift-space multipoles runs in 48\,s, about $19\,\mu$s per evaluation with the integration costing $2\,\mu$s. Automatic differentiation gives the Fisher matrix at almost no extra cost.
\end{enumerate}
The first call costs up to three orders of magnitude more than a cached one. Since the kernels and multipoles stay fixed during inference, this cost is paid only once. With \pylevin, Bessel integrals cost almost nothing inside a likelihood, and the runtime shifts to the rest of the model, such as the power spectrum.

\section*{Data availability}
\pylevin is available at \url{https://github.com/rreischke/levin_bessel} and on PyPI (\code{pip install pylevin}); the documentation is at \url{https://levin-bessel.readthedocs.io}.

\acknowledgments
RR thanks Alessio Spurio Mancini for valuable comments on the manuscript.
Additional software, not mentioned in the main text, used in this work includes \texttt{NumPy} \citep{Harris_numpy_2020}, \texttt{SciPy} \citep{Virtanen_scipy_2020}, \texttt{Matplotlib} \citep{Hunter_matplotlib_2007}, and \code{pybind11} \citep{pybind11_2017}.
We used Claude (Opus 5.5, Anthropic) via Claude Code to help interface with external code. The author produced and verified all results, code, and conclusions.

\vspace{.5cm}
\bibliographystyle{JHEP}
\bibliography{pylevin_two,more_bib}

\end{document}